\documentclass[article]{aa}     

\usepackage{graphicx}
\usepackage{txfonts}
\usepackage{lipsum}
\usepackage{subcaption}         
\usepackage{lscape}             
\usepackage{placeins}           
\usepackage[switch]{lineno} 
\usepackage{style_paper}

\begin{document}
\title{The Circumbinary Disk of HD\,34700A}
\subtitle{III. Methanol and formaldehyde line detections}


   \author{J. Stadler\inst{1}\corrauth{jochen.stadler@eso.org}\fnmsep\thanks{ESO Postdoctoral Fellow}
        \and C. Hernández-Vera\inst{2,3}\fnmsep$^{\star\star}$ \and
        M. Benisty\inst{4} \and F. Zagaria\inst{4} \and J. Bae\inst{5} \and A. S. Booth\inst{6} \and S. Facchini\inst{7} \and \\ D. Fasano\inst{8} \and 
        A. F. Izquierdo\inst{5,9} \and  G. Ricciardi\inst{1} \and J. Speedie\inst{10,11} \and R. Teague\inst{10} \and A. J. Winter\inst{12,4} \and L. Wölfer\inst{10}
        }

   \institute{European Southern Observatory, Karl-Schwarzschild-Str. 2, 85748 Garching bei München, Germany
   \and European Southern Observatory, Alonso de Córdova 3107, Casilla 19, Vitacura, Santiago, Chile
   \and Millennium Nucleus on Young Exoplanets and their Moons (YEMS)
   \and Max-Planck Institute for Astronomy (MPIA), Königstuhl 17, 69117 Heidelberg, Germany 
   \and Department of Astronomy, University of Florida, Gainesville, FL 32611, USA 
   \and Center for Astrophysics | Harvard \& Smithsonian, 60 Garden St., Cambridge, MA 02138, USA
   \and Universit\'a degli Studi di Milano, via Celoria 16, 20133 Milano, Italy 
   \and INAF - Osservatorio Astronomico di Roma, Via Frascati 33, 00078, Monte Porzio Catone, Italy
   \and NASA Hubble Fellowship Program Sagan Fellow 
   \and Department of Earth, Atmospheric, and Planetary Sciences, Massachusetts Institute of Technology, Cambridge, MA 02139, USA
   \and Heising-Simons Foundation 51 Pegasi b Fellow
   \and Astronomy Unit, School of Physics and Astronomy, Queen Mary University of London, London E1 4NS, UK 
   }

   \date{Received 21 September 2026 / Revised 18 November 2026 / Accepted 8 December 2026}
 
\abstract{
    Complex organic molecules (COMs), typically defined as carbon-bearing species containing at least six atoms, are considered fundamental precursors in prebiotic chemistry. The detection of oxygen-bearing COMs in Class II protoplanetary disks remains uncommon, mainly due to observational sensitivity limits and because they are commonly locked up in ices. Detections are most frequently reported around luminous Herbig stars, where COMs can sublimate from dust grain surfaces at spatial scales observable with ALMA.
    
    We search for molecular line emission in deep ($\approx0.3\,\,\mathrm{K\,kms^{-1}}$) ALMA Band 6 observations of the richly structured transition disk around the luminous Herbig spectroscopic binary HD\,34700A, which is potentially shaped by late-stage gas infall. Line emission signatures are identified via Keplerian line shifting and stacking, together with matched filtering of the visibilities.

    We identify six molecular lines, specifically one transition of the simplest COM methanol ($\rm CH_3OH$) and three para-transitions of formaldehyde (p-$\rm H_2CO$), spatially coinciding with the disk's continuum crescent. Applying the rotational diagram analysis across three emitting regions, we derive a peak $\rm H_2CO$ column density of \mbox{$\log N_{\rm T}=13.6\pm0.2\,\mathrm{cm}^{-2}$} with a temperature of \mbox{$T_{\rm rot}=95^{+58}_{-35}\,\mathrm{K}$} enclosing the $\rm CH_3OH$ emission peak. Assuming common excitation temperatures, we determine a peak column density ratio of ${\rm CH_3OH/H_2CO=4.9^{+1.8}_{-1.3}}$.

    The elevated formaldehyde excitation temperature at the $\rm CH_3OH$ emission peak suggests sublimation of both $\rm H_2CO$ and $\rm CH_3OH$ from icy grain mantels at this location. As methanol is a major constituent of interstellar ices, unlike $\rm H_2CO$, the above-unity ${\rm CH_3OH/H_2CO}$ abundance ratio further supports thermal desorption, even though it remains below the values reported for other Herbig disks. This discrepancy could be resolved if the excitation temperature of $T_\mathrm{rot}(\mathrm{CH_3OH})>T_\mathrm{rot}(\mathrm{H_2CO})$, for which further observations of additional $\rm CH_3OH$ transitions are needed.
  }


   \titlerunning{COMplex molecular lines in HD~34700A}
   \authorrunning{Stadler et al.}
   \maketitle
   \nolinenumbers

\section{Introduction}
The abundances of molecules in disks are generally governed by chemical processes set by photodissociation in the upper irradiated layers and freeze-out close to the midplane \citep{Oberg_ea_2023}. While there are abundant observations of simple molecules in disks, detections of complex organic molecules (COMs) are rare \citep[e.g.,][]{Dutrey_ea_1997, Carney_ea_2019, Oberg_ea_2021}. COMs, typically defined as carbon-bearing species containing at least six atoms, are regarded as important initial building blocks of life \citep{Oberg_2016_review}. CO hydrogenation on icy dust grain surfaces plays a crucial role in their formation, in particular for O-bearing COMs \citep[e.g.,][]{Herbst_Dishoeck_2009}. These molecules might be present in disks but are commonly not observable as they are locked up in ices situated at the cold disk midplane. For example, methanol ($\rm CH_3OH$), the simplest COM, is bound roughly five times more strongly than CO on interstellar water-rich ice surfaces \citep[e.g.,][]{Ahmad_ea_2026}.

The first detection of gas-phase methanol in protoplanetary disks was made toward TW~Hya, attributed to non-thermal photodesorption and dust evolution processes \citep{Walsh_ea_2016, Ilee_ea_2026}, and to date, $\rm CH_3OH$ has been detected in only six Class II disks \citep{Walsh_ea_2016, Booth_ea_2021a_Nat, vanderMarel_ea_2021b, Booth_ea_2023, Booth_ea_2025, Booth_ea_2026}. These are mostly associated with warm transition disks around bright Herbig stars where methanol is likely thermally desorbed from icy grains at illuminated cavity walls. Quantifying the $\rm CH_3OH$ reservoir in Class II disks is crucial, as it can drive more complex organic chemistry, such as the formation of sugar alcohols like glycerol, a key component of cell membranes \citep[e.g.][]{Fedoseev_ea_2017}. Since $\rm CH_3OH$ forms predominantly on grain surfaces \citep[e.g.,][]{Simons_ea_2020, Santos_ea_2022}, its detection may help determine whether the cold organic reservoir is inherited or reprocessed during the disk stage \citep{Visser_ea2009, Drozdovskaya_ea_2014}. The scarcity of gas-phase methanol detections is generally attributed to low disk midplane temperatures and the molecule's high binding energy, rather than its absence. Formaldehyde ($\rm H_2CO$), a key precursor of $\rm CH_3OH$ \citep[][]{Santos_ea_2022}, can form both in the gas phase and on icy grains \citep[e.g.,][]{Walsh_ea_2014}, but only grain-surface chemistry enables its subsequent hydrogenation to methanol. 

The $\rm CH_3OH/H_2CO$ column-density ratio can help discriminate between the main desorption mechanisms of $\rm CH_3OH$, distinguishing thermal from non-thermal ice desorption \citep[][]{Garrod_ea_2006}, as suggested by recent observations combined with chemical models \citep[][]{Evans_ea_2025}. Since $\rm CH_3OH$ is a major constituent of interstellar ice mantles \citep[][]{Boogert_ea_2015}, large ratios (${\rm CH_3OH/H_2CO\gg1}$) are usually associated with ice sublimation of inherited material from earlier stages \citep{Booth_ea_2021a_Nat}. In contrast, lower ratios (${\rm CH_3OH/H_2CO\sim1}$) are more consistent with non-thermal processing, such as photodesorption \citep[][]{Ilee_ea_2026}, which is considered much less efficient for $\rm CH_3OH$ than for $\rm H_2CO$ \citep{Bertin_ea_2016, Feraud_ea_2019}. Furthermore, at low temperatures (${<100\,\rm{K}}$), an important contribution to the observed $\rm H_2CO$ column density may come from gas-phase formation \citep[e.g.,][]{Terwisscha_ea_2021}. However, isolating the relative contributions of grain-surface and gas-phase formation pathways to observed $\rm H_2CO$ abundances remains challenging \citep[e.g.,][]{Loomis_ea_2015, Pegeues_ea_2020, Guzman_ea_2021, Hernandez_ea_2024, Alarcon_ea_2026}.

This paper focuses on HD\,34700, which is a $\sim$5\,Myr quadruple system located at $d=350.9$\,pc \citep{Gaia_2023} in the outskirts of Orion. It consists of a close ($a_{\rm bin}=0.25\,\mathrm{au}$) near-equal-mass Herbig Ae binary ($M_{\rm bin}=4M_\odot$, HD\,34700 AaAb, hereafter HD\,34700A), and two co-moving low-mass M-type companions at separations of $5\farcs2$ and $9\farcs1$ \citep{Sterzik2005, Gaia_2023}. Scattered light observations of \sys{} revealed a highly structured disk with a large inner dust-depleted cavity inside an elliptical ring from which several spiral arms emanate \citep[e.g.,][shown in Fig.\,\ref{fig:scat_cont}]{Monnier2019, Columba_ea_2024}. Recently, \citet{Stadler_ea_2026} analyzed the disk's CO gas kinematics and found evidence that the circumbinary disk is likely shaped by late-stage gas infall. 
The gas dynamics co-spatial with the continuum crescent further suggest that an anticyclonic vortex sustains the dust structure. In a complementary study, \citet{Fasano_ea_2026} modeled the continuum visibilities and found that \sys{} exhibits the second-highest azimuthal contrast ratio among the disks observed to date. \sys{} thus offers an opportunity to evaluate whether the observed association between warm, asymmetric Herbig disks and gas-phase methanol also applies to a dynamically complex circumbinary disk. 

In this third paper of the series, we report serendipitous molecular line detections in the Band 6 continuum spectral window towards \sys{}. Specifically, the $7^\mathrm{th}$ detection of gas-phase $\rm CH_3OH$ in a protoplanetary disk, together with three transitions of its precursor molecule $\rm H_2CO$. The paper is structured as follows: Section~\ref{sec:obs} introduces the observations and methodology, Section~\ref{sec:results} presents our results, Section~\ref{sec:disc} provides a discussion of the results, and Section~\ref{sec:concl} finishes with our summary.

\section{Observations and line identification} \label{sec:obs}
We investigate the two continuum spectral windows (\mbox{contSPWs}) of the ALMA Band 6 observations towards HD\,34700 (2022.1.00760.S; PI: Stadler) initially presented in \citet{Stadler_ea_2026}. The observations have over 10 hours of on-source integration time, making them the fourth-deepest observations of a planet-forming disk in the ALMA archive up to February 2026 \citep{Kurtovic_ea_2026_archive}. While the dataset was designed to study the circumbinary disk gas kinematics focusing on CO molecular lines, two SPWs targeted the continuum emission centered at 218.0 and 232.6~GHz, each with a total bandwidth of 1.9~GHz and a native channel spacing of 976.6~kHz ($\approx1.4\,$\kmsec{}).

The dataset was self-calibrated as described in \citet{Stadler_ea_2026} using \texttt{CASA v.6.2.1} \citep{CASA_Team_ea_2022} following the procedure of the exoALMA collaboration presented in \citet{loomis2025}. In this work, we investigate self-calibrated continuum-subtracted continuum SPWs measurement sets (ms) for molecular lines. Details on the imaging part can be found in Appendix~\ref{app:detections}.

We search for molecular lines in two ways. First, the line spectra are spectrally shifted in the image plane to correct for the Keplerian rotation of the disk and then stacked to obtain a spatially integrated line profile, hence boosting the signal-to-noise ratio \citep{Yen_ea_2016}. We apply this method as implemented in the \texttt{GoFish} package \citep{Teague_2019_gofish}, using the same disk geometrical properties as for the Keplerian CLEAN mask and spatially integrating within a circle of $1\farcs0$ in radius, which is the maximum spatial extent in the integrated moment map of the brightest formaldehyde line. As a second step, we apply a matched filter analysis directly to the visibilities as implemented in \texttt{VISIBLE} \citep{Loomis_ea_2018}, circumventing limitations linked to image reconstruction. We used the same Keplerian mask used for CLEANing as the model filter to search for similar Keplerian emission patterns in the $uv-$plane. 

We report molecular line transitions as detected if they meet both criteria: a spectral response in the matched filter above $5\sigma_\mathrm{resp}$ and integrated line fluxes in the shifted-stacked spectra above $3\sigma_\mathrm{MAD}$, based on the median absolute deviation (MAD) defined as ${\sigma_{\rm MAD}=1.4826\times \mathrm{median}(|F_\mathrm{int}-\mathrm{median}(F_\mathrm{int})|)}$ \citep[e.g.,][]{leys+2013, Izquierdo_ea_2026b}. It provides an estimate of the statistical dispersion of the measured integrated line flux ($F_\mathrm{int}=S_\nu \Delta \nu$), equivalent to the standard deviation for normally distributed data while remaining robust to a small number of outliers, such as the detected molecular line peaks. Identified molecular lines were then imaged using a CLEAN mask with the \texttt{keplerian\_mask} package \citep{Teague_2020_keplmask}. The peak intensities and RMS noise levels for all line cubes are listed in Table\,\ref{tab:line_detections}.

\begin{figure*}[t!]
    \centering
    \includegraphics[width=0.9\linewidth]{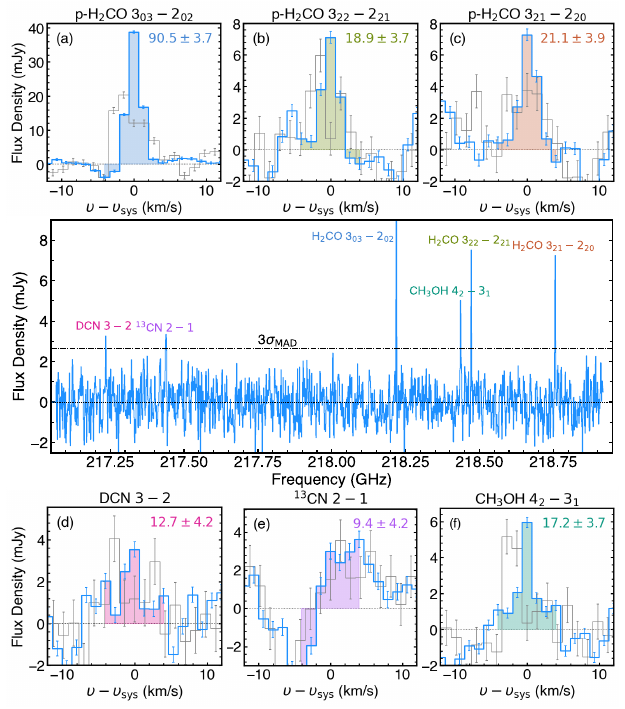}
    \caption{Molecular line detections in the 218.0\,GHz continuum spectral window. The middle panel shows the shifted-stacked spectrum; the detected molecular line transitions above $3\sigma_\mathrm{MAD}=2.7\,\mathrm{mJy}$ are indicated in colored text next to their peaks. The top and lower panels show the native (grey) and shifted-stacked (blue) spectra of each molecular line, with error bars showing the standard deviations within each spectral integrated bin. The colored shaded areas beneath the shifted spectra indicate the region integrated over to measure the line flux, with integrated fluxes indicated in the upper right corners in units of mJy\,km\,s$^{-1}$.
    }
    \label{fig:contspw_integr_lines}
        \vspace{-5mm}
\end{figure*} 

\section{Results} \label{sec:results}
\subsection{Line detections \& fluxes} \label{sec:line_det}
We identify six molecular line transitions that satisfy the aforementioned criteria: three para transitions of formaldehyde (p-$\rm H_2CO$), the cyanide-radical isotopologue ($^{13}$CN), deuterated hydrogen cyanide (DCN), and methanol ($\rm CH_3OH$). In Figure\,\ref{fig:contspw_integr_lines}, we show the $218.0\,$GHz \mbox{contSPW} spectrum, together with the integrated and shifted-stacked spectra for the detected molecular lines. Already from within the shifted contSPW spectra, the bright formaldehyde and methanol detections are clearly seen. The fainter spectral peaks of $^{13}$CN and DCN are supported by significant ($>5\sigma_\mathrm{resp}$) spectral responses in the matched filtering, as shown in Fig.~\ref{fig:filter_resp_218} in the Appendix. No robust line detections are made in the 232.6~GHz contSPW (see Appendix \ref{app:match_filter}). We report the molecular line transition characteristics, together with the measured fluxes, in Table\,\ref{tab:line_detections} of the Appendix. 

\subsection{Moment maps} \label{sec:moments}

\begin{figure*}[t!]
    \centering
    \includegraphics[width=0.95\linewidth]{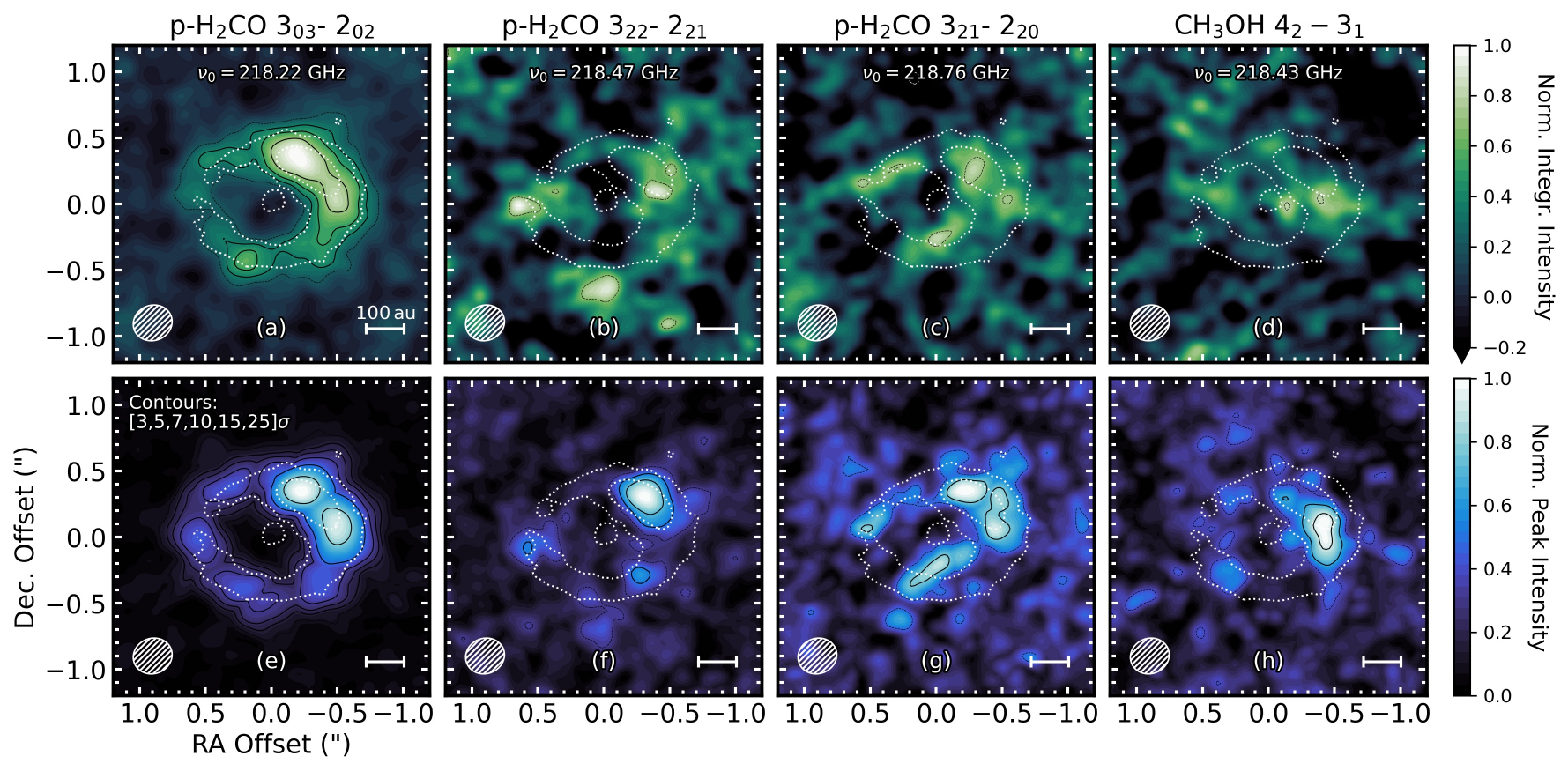}
    \caption{Moment maps of the brightest molecular lines. Integrated intensity (moment 0, top panel) and peak intensity (moment 8, bottom panel) maps for the formaldehyde and methanol line detections. The black contours are drawn at $3\,\sigma$ (dashed) and [5,7,10,15,25]\,$\sigma$ (solid) levels for each respective line. In all sub-figures, the beam sizes are plotted in the lower-left corner, along with a 100\,au scale bar. The white dotted contours in the figures trace the continuum emission, as in Figure\,\ref{fig:scat_cont}\,b).}
    \label{fig:funky_lines}
    \vspace{-3mm}
\end{figure*} 

We create moment maps from the molecular line image cubes using the Python package \texttt{bettermoments} \citep{bettermoments}. We collapse all cubes, considering (or integrating over) a total of seven channels centered on the lines' rest frequencies. This corresponds to a linewidth of $\approx10\,$\kmsec{}, in line with the Keplerian rotation of the \thCOfull{} molecular line's total linewidth \citep{Stadler_ea_2026}. We refrain from using sigma-clipping or a Keplerian mask for the map computations, as it does not improve them due to channelization effects of the poor spectral resolution.

Figure~\ref{fig:funky_lines} displays the integrated and peak intensity moment maps for the brightest detected molecular lines. The emission morphology of these four lines is similar, as they follow the dust continuum emission (white contours) and peak co-spatial with the dust crescent. The intensity peak of methanol (Fig.\,\ref{fig:funky_lines}(h)) is offset from the dust crescent's eye, lagging behind the disk's counterclockwise rotation. Interestingly, both the brightest and faintest $\rm H_2CO$ lines (Fig.~\ref{fig:funky_lines}(e)+(g)) also display a secondary peak at the same spatial location. However, given the low signal-to-noise ratio of $\rm CH_3OH$ and the faint $\rm H_2CO$ transitions, the apparent difference in emission morphology is likely an imaging artifact, potentially related to continuum over-subtraction, rather than a physical effect. In particular, both para-$\rm H_2CO$ transitions, $J=3_{2,2}-2_{2,1}$ and $J=3_{2,1}-2_{2,0}$, are expected to originate from the same regions and exhibit similar fluxes, given their nearly identical upper energy levels and Einstein-$A$ coefficients (see Table\,\ref{tab:line_detections}).

\subsection{Rotational temperature and column densities} \label{sec:Trot_density}
Following the detections of three $\rm{H_2CO}$ transitions, we can measure its excitation temperature $T_\mathrm{rot}$ and total column density $N_\mathrm{T}$ via a rotational diagram analysis \citep{Goldsmith_ea_1999}. Unfortunately, this is not possible for $\rm CH_3OH$, for which only a single transition is detected. Therefore, assuming that $\rm H_2CO$ and $\rm CH_3OH$ share a common origin and arise from similar disk layers, we perform a joint fit of both species by adopting a common $T_{\rm rot}$ and treating the $\rm CH_3OH/H_2CO$ column-density ratio as a free parameter.

\begin{table*}[ht]
\centering
\renewcommand{\arraystretch}{1.3}
\begin{tabular}{lcccc}
\hline
Region & $\log N_{\rm T} [\mathrm{cm^{-2}}]$ & $T_{\mathrm{rot}}$ [K] & $\mathrm{CH_3OH/H_2CO}$ & $\Omega$ [sr] \\
\hline
$\rm CH_3OH$ peak & $13.62^{+0.23}_{-0.21}$ & $95^{+58}_{-35}$ & $4.9^{+1.8}_{-1.3}$ & $8.2 \times 10^{-12}$ \\
$\rm H_2CO$ peak  & $13.32^{+0.22}_{-0.12}$ & $54^{+35}_{-15}$ & $2.1^{+1.9}_{-1.0}$ & $1.4 \times 10^{-11}$\\
Disk-averaged  & $13.23^{+0.09}_{-0.08}$ & $55^{+17}_{-11}$ & $2.9^{+0.9}_{-0.7}$ & $6.0 \times 10^{-11}$ \\
\hline
\end{tabular}
\caption{Formaldehyde rotational diagram analysis. Best-fit column densities, rotational temperatures, and $\rm CH_3OH/H_2CO$ abundance ratios for the three flux-extracted regions, given their solid angles $\Omega$, assuming the same $T_{\mathrm{rot}}$ and its uncertainty for $\mathrm{CH_3OH}$ when calculating the column density ratios.}
\label{tab:h2co_rotdiag}
\end{table*}

Following \citet{Loomis_ea_2018_trot}, we constructed a likelihood function, $\mathcal{L}(\mathrm{data},N_{\mathrm{T,H_2CO}},T_{\mathrm{rot}},{\rm{CH_3OH/H_2CO\,ratio}})$, and used the affine-invariant Markov Chain Monte Carlo (MCMC) algorithm implemented in the \code{emcee} package \citep{Foreman-Mackey2013} to model the observed data posteriors to predictions from local thermodynamic equilibrium. To account for opacity effects, we performed iterative fits following \citet{Pegeues_ea_2020}, including an optical-depth correction. The rotational diagram analysis was then conducted by measuring integrated fluxes across three emitting regions: an elliptical aperture with $R=1\farcs0$ for disk-averaged fluxes, and azimuthal wedges isolating the $\rm{H_2CO}$ and $\rm{CH_3OH}$ emission peaks, respectively. The methodology is detailed in Appendix~\ref{app:peak_dens}, which also presents a figure illustrating the applied flux masks (Fig.~\ref{fig:flux_masks}) and the corresponding rotational diagrams (Fig.~\ref{fig:h2co_Trot}).

The best-fit results are provided in Table~\ref{tab:h2co_rotdiag}. Notably, the $\rm{H_2CO}$ emitting region surrounding the methanol emission peak exhibits a higher rotational temperature and column density compared to the region encompassing the formaldehyde peak. However, the uncertainties remain substantial, and all values are consistent within their respective error margins. This is likely because the two fainter $\rm{H_2CO}$ transitions probe similar upper-state energies ($E_\mathrm{u}$), limiting the leverage on the excitation temperature. Nevertheless, all derived rotational temperatures exceed the peak brightness temperature of the optically thick \twCOfull{} line \citep[$T_{\rm b}\approx35\,$K,][]{Stadler_ea_2026}. The last column of Table~\ref{tab:h2co_rotdiag} shows the best-fit results for the $\rm CH_3OH/H_2CO$ ratios, which all exceed unity. Consistent with expectations, the highest abundance ratio, ${\rm CH_3OH/H_2CO=4.9^{+1.8}_{-1.3}}$, is observed within the region surrounding the $\rm{CH_3OH}$ peak.

\vspace{-2mm}
\section{Discussion} \label{sec:disc}
We now discuss whether the formaldehyde excitation temperatures and $\rm CH_3OH/H_2CO$ column-density ratios derived for the individual emitting regions can help constrain the methanol desorption pathway in \sys{}. All derived ratios are lower than those measured in other Class~II disks around luminous Herbig stars with $\rm CH_3OH$ detections as shown in Table~\ref{tab:ratios}. First, we assess the possibility of sublimation by estimating the midplane irradiation temperature via ${T_{\rm{mid}} (R) = \left(\phi_\mathrm{irr}L_*/{8 \pi R^2 \sigma_\mathrm{SB}} \right)^{1/4}}$ \citep{DAlessio_ea_2001}. For the combined luminosity of the binary, $L_{\rm bin}=(13+12)\,L_\odot=25\,L_\odot$ \citep[][]{Torres2004, Monnier2019} and optimistically assuming ${\phi_\mathrm{irr}=0.05}$, the resulting midplane temperature would be ${T_{\rm mid}(R\approx150\,\mathrm{au})\gtrsim30\,\mathrm{K}}$ at the dust crescent's location. This value represents a lower limit, as this simple power-law generally underestimates the actual temperatures due to the irradiated cavity wall \citep[see Appendix B;][]{vanderMarel_ea_2026}. While $T_\mathrm{mid}$ exceeds the CO freeze-out threshold of ${\sim20\,\mathrm{K}}$, it remains below the thermal sublimation temperatures of $\rm H_2CO$ \citep[$76\,\mathrm{K}$;][]{Feraud_ea_2019} and $\rm CH_3OH$ \citep[$\sim100\,\mathrm{K}$;][]{Green_ea_2009}, suggesting that these species remain predominantly frozen onto grain surfaces. To achieve local disk temperatures above these sublimation thresholds, vertical transport of grains may occur, as expected at the site of a potential anticyclonic vortex \citep[e.g.,][]{Meheut_ea_2010}, as also suggested for IRS\,48 \citep[][]{vanderMarel_ea_2014}. Furthermore, the suggested late-stage gas infall in \sys{} \citep{Stadler_ea_2026} may enhance vertical mixing of material between the disk atmosphere and midplane \citep[e.g.,][]{Huhn_ea_2026, Yun_ea_2026}.

\begin{table}[b] 
\caption{$\rm CH_3OH$/$\rm H_2CO$ column density ratios}                 
\label{table:1}    
\centering                        
\begin{tabular}{c c c c}      
\hline\hline               
Source & Ratio &  Reference \\         
\hline       
\\[-2.7mm]
   HD\,34700A & $4.9^{+1.8}_{-1.3}$  & this work \vspace{0.5mm} \\ 
   TW\,Hya    & $1.27\pm0.13$  & [1]\\ 
   IRS\,48    & $14\pm1$  & [2] \\    
   HD\,100546 & $15\pm5$  & [3]  \\
   HD\,169142 & $25\pm10$ & [4]  \\
   HD\,100453 & $25\pm8$  & [5]  \\
\hline         
\end{tabular}
\caption*{References: [1]~\citet{Carney_ea_2019}, [2]~\citet{Booth_ea_2024b}, [3]~\citet{Evans_ea_2025}, [4]~\citet{Booth_ea_2023}, [5]~\citet{Booth_ea_2025}.}
\label{tab:ratios}
\vspace{-8mm}
\end{table}

Chemical models indicate that $\mathrm{CH_3OH / H_2CO}$ ratios near unity, as observed in TW\,Hya \citep[e.g.,][]{Carney_ea_2019} and in the outer continuum ring ($R\approx200\,\mathrm{au}$) of HD\,100546 \citep{Evans_ea_2025}, are consistent with non-thermal photodesorption of methanol into the gas phase. While our peak $\mathrm{CH_3OH / H_2CO}$ ratio exceeds unity, which is generally consistent with thermal desorption, it remains below those reported for other Herbig disks. This may result from several factors. First, despite its higher luminosity, the dust cavity in \sys{} is cooler, with the continuum peak located at $R\geq120\,\mathrm{au}$ compared to $R\sim60\,\mathrm{au}$ in IRS\,48 and $R\sim30\,\mathrm{au}$ in HD\,100546 \citep[][respectively]{vanderMarel_ea_2021b, Booth_ea_2021a_Nat}.Second, optical depth effects may contribute to the reduced line fluxes. The modeled opacities of all $\rm H_2CO$ and $\rm CH_3OH$ lines, as determined from the rotational-diagram analysis, remain below $\tau<0.1$, indicating that the line emission is optically thin. Nevertheless, the offset of the methanol emission peak from the dust crescent center (Fig.~\ref{fig:funky_lines}\,h), also seen in $\rm H_2CO$ (Fig.~\ref{fig:funky_lines}\,e,g), may result from absorption and over-subtraction of the optically thick dust continuum \citep[e.g.,][]{Boehler_ea_2017, Weaver_ea_2018}, which particularly affects integrated moment maps. A similar effect was proposed for IRS\,48 by \citet{Temmink_ea_2025}, who demonstrated that the main $\rm H_2CO$ emission is optically thick through observations of its H$_2$$^{13}$CO isotopologue. Accounting for these optical depth effects implies a lower $\rm CH_3OH$$/$$\rm H_2CO$ abundance ratio in IRS\,48 \citep{Temmink_ea_2025}, consistent with our value.

Third, while the excitation temperature of $\rm CH_3OH$ in \sys{} remains unconstrained, the formaldehyde excitation temperature determined at the methanol peak exceeds both the value extracted around the formaldehyde peak and the disk-averaged value. All measured temperatures are higher than those typically associated with non-thermal desorption \citep[$T_{\rm ex}\lesssim30\,\mathrm{K}$; e.g.,][]{Pegeues_ea_2020, Chevalier_ea_2026, Alarcon_ea_2026}, which indicate sublimation of $\rm H_2CO$ ice at the methanol emission peak.

We remind the reader that our analysis assumes the same rotational temperature for both species, although this assumption may not necessarily hold. In the Herbig disk around HD\,100546, \citet{Evans_ea_2025} found that the $\rm CH_3OH$ temperature may be twice that of $\rm H_2CO$, regardless of whether desorption is thermal or non-thermal. Previous studies have also adopted different rotational temperatures when deriving abundance ratios, such as for HD\,169142 \citep{Booth_ea_2023}. Assuming $T_{\rm rot}(\rm CH_3OH) > T_{\rm rot}(\rm H_2CO)$ is physically justified, since the binding energy of $\rm CH_3OH$ exceeds that of $\rm H_2CO$ \citep{Ahmad_ea_2026}. Repeating our analysis with ${T_{\rm rot}(\rm CH_3OH)=2\times T_{\rm rot}(\rm H_2CO)}$ yields a column-density ratio of ${\rm CH_3OH/H_2CO=12.4^{+5.3}_{-3.6}}$, which aligns more closely with values reported in the literature. Therefore, we argue that the peak ratio of $\rm CH_3OH/H_2CO=4.9$ should be considered a lower limit, as the inferred ratio increases if $T_{\rm rot}(\rm CH_3OH) > T_{\rm rot}(\rm H_2CO)$. In contrast, it is unlikely that $T_{\rm rot}(\rm CH_3OH) < T_{\rm rot}(\rm H_2CO)$. The only reported evidence for this scenario is from IRS\,48, where the derived $\rm CH_3OH$ rotational temperature is significantly influenced by non-LTE effects and does not directly trace the gas temperature \citep{Temmink_ea_2025}.

Finally, we note that the methanol detections reported for the sources in Table~1 are almost exclusively based on higher-frequency ALMA Band~7 transitions, which generally exhibit stronger line emission than the Band~6 transition detected here. Combined with the relatively low signal-to-noise ratio of our $\rm CH_3OH$ detection, this may affect the derived $\rm CH_3OH/H_2CO$ ratio. Nevertheless, our available data favor thermal desorption of both $\rm H_2CO$ and $\rm CH_3OH$ at the methanol peak position. Additional transitions spanning a broader range of $E_{\rm u}$ are required to better constrain the excitation temperatures of both species.
Higher-$E_{\rm u}$ $\rm H_2CO$ transitions could further test whether late-stage gas infall \citep{Stadler_ea_2026} alters the disk chemistry in \sys{}, as recently suggested for HD\,142527 \citep{Temmink_ea_2026}.

\section{Summary} \label{sec:concl}
This paper reports detections of molecular lines, specifically the complex organic molecule methanol and its precursor, formaldehyde, in the transition disk around the Herbig binary \sys{}. We computed a peak $\rm H_2CO$ excitation temperature of $T_{\rm rot}\approx100\,\mathrm{K}$ coinciding with the methanol emission peak that suggests sublimation of both $\rm H_2CO$ and $\rm CH_3OH$ from icy grain mantels at this location. While the peak column-density ratio, ${\rm CH_3OH/H_2CO}=4.9^{+1.8}_{-1.3}$ (assuming a common $T_{\rm rot}$), exceeds unity and hence further supports thermal desorption, it remains lower than the values reported for other Herbig disks in the literature. This discrepancy could be resolved if the excitation temperature of $\rm CH_3OH$ is higher than that of $\rm H_2CO$. Further $\rm CH_3OH$ observations are therefore needed to distinguish between non-thermal desorption, sublimation driven by vertical transport within a potential anticyclonic vortex, or replenishment through late-stage infall in this complex circumbinary disk.

\begin{acknowledgements}
      We thank the anonymous referee for their constructive feedback, which significantly improved the quality of this work. We further thank Anna Miotello, Catherine Walsh, John Ilee, and  Milou Temmink for useful discussions. 
      J.S. acknowledges assistance from Allegro, the European ALMA Regional Center node in the Netherlands. J.S. further acknowledges the use of AI-assisted tools for improving written language, supporting coding tasks, and assisting with information retrieval, with all outputs reviewed and verified by the author.
      C.H.-V. acknowledges support from the ANID -- Millennium Science Initiative Program -- Center Code NCN2024\_001.
      This project has received funding from the European Research Council (ERC) under the European Union’s Horizon 2020 research and innovation programme (PROTOPLANETS, grant agreement No. 101002188). 
      SF acknowledges financial contribution from the European Union (ERC, UNVEIL, 101076613). Views and opinions expressed are however those of the authors only and do not necessarily reflect those of the European Union or the European Research Council. Neither the European Union nor the granting authority can be held responsible for them.
      J.Sp. acknowledges financial support from the Heising–Simons Foundation through the 51 Pegasi b Fellowship (grant \#2025-5885). 
      
      This paper makes use of the following ALMA data: ADS/JAO.ALMA\#2022.1.00760.S. ALMA is a partnership of ESO (representing its member states), NSF (USA), and NINS (Japan), together with NRC (Canada),  NSC and ASIAA (Taiwan), and KASI (Republic of Korea), in cooperation with the Republic of Chile. The Joint ALMA Observatory is operated by ESO, AUI/NRAO, and NAOJ. \\

      \textit{Software}: \texttt{analysisUtils} \citep{Hunter_ea_2023}, \texttt{Bettermoments} \citep{bettermoments}, \texttt{CARTA} \citep{Comrie_2021_carta}, \texttt{CASA} \citep{McMullin2007, CASA_Team_ea_2022},       \code{CMasher} \citep{van_der_Velden2020_cmasher}, \code{emcee} \citep{Foreman-Mackey2013}, \texttt{GoFish} \citep{Teague_2019_gofish}, \texttt{VISIBLE/matched\_filter} \citep{Loomis_ea_2018}, \texttt{Matplotlib} \citep{Hunter_mpl}, \texttt{Numpy} \citep{vanderWalt_np}, \texttt{reduction\_utils} scripts by the DSHARP, MAPS and exoALMA ALMA Large Programs \citep{Andrews_ea_2018, czekala2021, loomis2025}, \texttt{Scipy} \citep{Virtanen_scipy}.\\

      \textit{Data availability}: The data products presented in this work, as well as those from other papers in this series, are publicly available on Zenodo (\href{https://zenodo.org/records/24132470}{DOI:10.5281/zenodo.24132470}).

\end{acknowledgements}

\bibliographystyle{aa} 
\bibliography{mybib} 

\begin{appendix}
\nolinenumbers

\onecolumn

\section{Imaging and line detections} \label{app:detections}
For an initial investigation, the self-calibrated continuum-subtracted contSPWs were imaged in \texttt{specomde=`cube'} using the same elliptical CLEANing mask as the continuum with a semi-major axis of $1\farcs2$ and an inclination of 40\degree{} \citep{Stadler_ea_2026}. To maximize faint line detections, we applied \texttt{tclean} with a \texttt{robust} parameter of 1.5 \citep{Briggs_1995}, a $uv$-taper of 0.2, a conservative \texttt{gain=0.02}, and a coherent channel width of 1.4\,\kmsec{} for both SPWs, CLEANing down to $3\sigma$. This set of imaging parameters was found to maximize the balance between angular resolution and the required sensitivity for line detections and resulted in a beam of $301\times267\,$ mas$^{2}$ ($-1$\degree). 

Molecular lines are robustly identified via shifting and stacking of the contSPWs spectra \citep{Yen_ea_2016} combined with a matched Keplerian filter applied to the visibilities to detect weak spectral lines \citep{Loomis_ea_2018}, as described in Section\,\ref{sec:obs}. Identified molecular lines were then imaged using a CLEAN mask using the \texttt{keplerian\_mask} package \citep{Teague_2020_keplmask} that accounts for the Keplerian rotation of the disk. The mask was created using the derived stellar and disk parameters of the \thCO{} Keplerian fit of \sys{} \citep[see Tab. C.1 in][]{Stadler_ea_2026} radially extending from $R=0\farcs2-0\farcs8$ (in line with the continuum emission) and smoothed by one beam size. Using the Keplerian CLEAN mask, all molecular line cubes were then imaged with the same \texttt{tclean} setup as for the contSPWs, except CLEANing down to $1\sigma$. This resulted in a beam size of $298\times268\,$ mas$^{2}$ (110\degree).

In Table\,\ref{tab:line_detections}, we list the molecular line properties (as described in Section\,\ref{sec:obs}), together with their cubes' root-mean-squared (RMS) uncertainties measured in a line-free annulus extending $R=3\farcs0-4\farcs0$ from the binary, the peak signal-to-noise ratios (SNRs), and the integrated line fluxes. Line fluxes were measured in the Keplerian-shifted spectra of each line within 7 channels centered around the line's rest frequency (colored shaded area beneath histograms in Fig.\,\ref{fig:contspw_integr_lines}). Line flux uncertainties are reported as $ \sigma_{\mathrm{flux}} =    \sigma_{\mathrm{rms}} \cdot \Delta V \cdot \sqrt{N_{\mathrm{channels}} \, N_{\mathrm{beams}}}$ \citep[similar to][]{Evans_ea_2025}, with the channel spacing $\Delta V=1.4$\kmsec{}, the number of integrated channels $N_\mathrm{channels}=7$, and the numbers of beams $N_\mathrm{beams}=28.3$ that fit within the $1\farcs0$ ellipse used to extract the disk-averaged flux ($\Omega=6.0\cdot 10^{-11}\,\mathrm{sr}$). 

Table\,\ref{tab:non_detections} lists notable non-detection of molecular species in both continuum spectral windows. No additional $\rm H_2CO$ transitions are covered in our frequency range. The only relevant $\rm CH_3OH$ transition is the $10_{2,8}-9_{3,7}$ line, which is not detected in either the matched-filter analysis or the integrated spectrum. Even assuming an optimistic rotational temperature of methanol of $T^{\rm CH_3OH}_{\rm rot}=150\,\mathrm{K}$, we estimate a disk-integrated flux below our detection limit.

%
\begin{table*}[h]
\centering
\begin{threeparttable}
{\renewcommand{\arraystretch}{1.3}
\caption{Molecular species detected in HD34700\,A} \label{tab:line_detections}
\begin{tabular}{c c c c  c c c c c}
\hline \hline
\multirow{2}{*}{Molecule} & \multirow{2}{*}{Transition} & \multicolumn{1}{c}{Freq.} & \multicolumn{1}{c}{$\log \left(A_{ul}\right)$} & \multirow{1}{*}{$E_{\text {u}}$} &  \multicolumn{1}{c}{Peak int.} & \multicolumn{1}{c}{RMS} & \multirow{2}{*}{SNR} & \multicolumn{1}{c}{Int. Flux} \\

&  &  \multicolumn{1}{c}{(GHz)} & \multicolumn{1}{c}{($\mathrm{s}^{-1}$)} & (K)  & \multicolumn{1}{c}{(mJy\,bm$^{-1}$)} & \multicolumn{1}{c}{(mJy\,bm$^{-1}$)} &  & \multicolumn{1}{c}{(mJy km s$^{-1}$)}\\
(1) & (2) & (3) & (4) & (5) & (6) & (7) & (8) & (9) \\
\hline 
$^{13}$CN & $N=2-1, J=\rm{blend}^\star$ & 217.44372 & $-4.36$ & 15.7  & 0.94 & 0.214 & 4.4 & $9.4\pm4.2$\\ 
p-$\rm H_2CO$ & $J=3_{0,3}-2_{0,2}$ & 218.22219 &$ -3.55$ & 21.0 &  6.03 & 0.190 & 31.7 & $90.5\pm3.7$\\ 
        & $J=3_{2,2}-2_{2,1}$ & 218.47563 &  $-3.80$ & 68.0 &  1.85 & 0.188 & 9.8 & $18.9\pm3.7$\\ 
        & $J=3_{2,1}-2_{2,0}$  & 218.76007 & $ -3.80$ & 68.1 & 1.30 & 0.199 & 6.6 & $21.1\pm3.9$\\ 
$\rm CH_3OH$& $J=4_2-3_1$          & 218.44006 & $-4.33$  & 45.5 & 1.46 & 0.188 & 7.8 & $17.2\pm3.7$\\ 
DCN & $J= 3 - 2 , F= 2- 1$  & 217.23840 & $-3.42$ & 20.9 & 1.12 & 0.215 & 5.2 & $12.7\pm4.2$\\ 
\hline
\end{tabular}
}
\begin{tablenotes}
      \small
      \item Columns - (1): Molecular species. (2): Molecular transition. (3): Rest frequency. (4): Einstein-A coefficient. (5): Upper energy level. (6): Peak intensity and (7) RMS noise measured in a line-free annulus extending $R=3\farcs0-4\farcs0$ from the source center, both at a beam size of $298\times268\,\mathrm{mas}^{2}$ (110\degree) for all lines. (8): Peak SNR. (9): Integrated flux measured from the shifted-stacked spectra over a linewidth of $9.8\,$\kmsec{} centered at the lines' rest frequency. The flux uncertainty is measured as $ \sigma_{\mathrm{flux}} =   \sigma_{\mathrm{rms}} \cdot \Delta V \cdot \sqrt{N_{\mathrm{channels}} \, N_{\mathrm{beams}}}$\citep[similar to][]{Evans_ea_2025}. Spectroscopic constants were taken from CDMS \citep[][]{Endres_ea_2016}. 
      \item[$*$] Blend of hyperfine lines $J=\frac{5}{2}-\frac{3}{2}, F_1=2-1, F=1-1$, $J=\frac{3}{2}-\frac{2}{2}, F_1=2-1, F=1-1$ and $F=2-2$ at the same rest frequency. We attempted to image the other hyperfine transitions, some with higher Einstein A coefficients, covered by our observations; however, none were detected.
    \end{tablenotes}
\end{threeparttable}
\end{table*}

\begin{table*}[h]
\centering
\begin{threeparttable}
{\renewcommand{\arraystretch}{1.3}
\caption{Non-detected molecular transitions in HD34700\,A} \label{tab:non_detections}
\begin{tabular}{c c c c c c c c}
\hline \hline
\multirow{2}{*}{Molecule} & \multirow{2}{*}{Transition} & \multicolumn{1}{c}{Freq.} & \multicolumn{1}{c}{$\log \left(A_{ul}\right)$} & \multirow{1}{*}{$E_{\text {u}}$} &  \multicolumn{1}{c}{RMS} \\

&  &  \multicolumn{1}{c}{(GHz)} & \multicolumn{1}{c}{($\mathrm{s}^{-1}$)} & (K)  & \multicolumn{1}{c}{(mJy\,bm$^{-1}$)} \\
(1) & (2) & (3) & (4) & (5) & (6) \\
\hline 
CH$_3$OCHO & $J=7_{3,5}-6_{1,6}$  & 217.23756 & $-6.53$ & 22.5 & 0.214  \\
SiS$^\star$  & $J=12-11$  & 217.81747 & $-3.76$ & 68.0 & --  \\
CH$_3$$^{18}$OH& $J=5_{0,5}-4_{0,4}$& 231.68668 & $-4.24$ & 46.2 & 0.196  \\ 
$\rm CH_3OH$$^\star$ & $J=10_{2,8}-9_{3,7}$ & 232.41859 & $-4.70$ & 165.4 & -- \\

\hline
\end{tabular}
}
\begin{tablenotes}
      \small
      \item Columns - (1): Molecular species. (2): Molecular transition. (3): Rest frequency. (4): Einstein-A coefficient. (5): Upper energy level. (6) RMS noise at a beam size of $298\times268\,\mathrm{mas}^{2}$, identically measured as explained in Table\,\ref{tab:line_detections}. 
      \item[$*$] Molecular transitions that have not been imaged, as no tentative detections are found in either the spectra or the matched-filtering analysis.
\end{tablenotes}
\end{threeparttable}
\end{table*}

\section{Matched filtering} \label{app:match_filter}
\begin{figure}[h]
    \centering
    \includegraphics[width=0.7\linewidth]{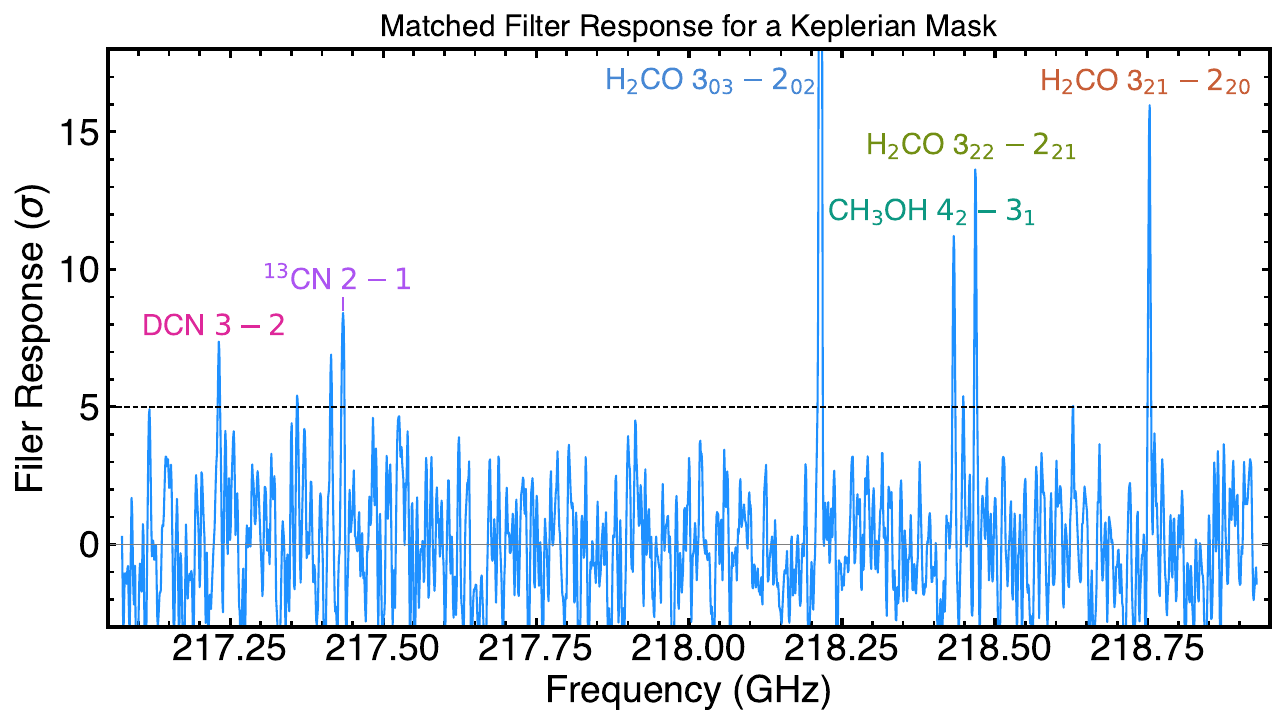}
    \caption{Matched filter response for the 218.0~GHz continuum spectral window. Molecular lines with a filter response above $5\sigma_\mathrm{resp}$ and corresponding integrated emission above $3\sigma_\mathrm{MAD}$ (see Fig.\,\ref{fig:contspw_integr_lines}) are indicated by colored text next to their peaks. No reasonable molecular line was identified corresponding to the $\approx7\sigma_\mathrm{resp}$ response peak at $\nu_0\approx217.416\,\mathrm{GHz}$ next to $^{13}\mathrm{CN}$.}
    \label{fig:filter_resp_218} 
\end{figure}

\begin{figure}[h]
    \centering
    \includegraphics[width=0.6\linewidth]{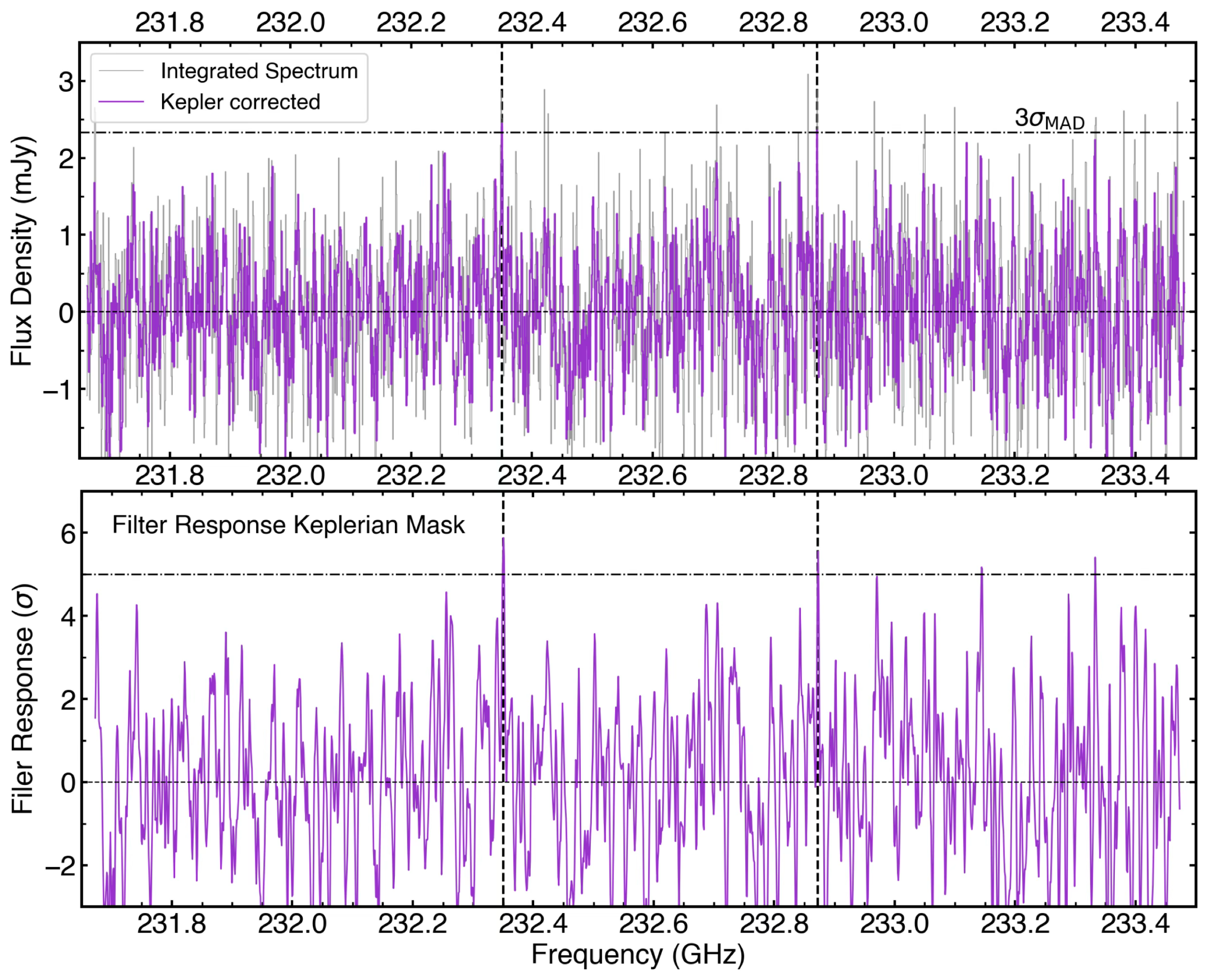}
    \caption{Molecular line non-detections in the 232.6~GHz continuum spectral window. The upper panel shows the integrated (gray) and Keplerian-shifted and stacked (orchid) spectrum. The lower panel shows the matched filter response to the Keplerian mask. Two frequencies at $\nu_0=[232.3503,232.8724]\,\mathrm{GHz}$ have a filter response and shifted-stacked integrated emission just above $5\sigma_\mathrm{resp}$ and $3\sigma_\mathrm{MAD}=2.3\,\mathrm{mJy}$, respectively, highlighted by vertical dashed lines. However, no reasonable matching molecular lines were identified. The remaining two peaks above $5\sigma_\mathrm{resp}$ in the filter response are monochromatic (one single frequency above threshold), and we attribute them to noise.}
    \label{fig:232cspw_spectra_filter} 
\end{figure}

In Figures \ref{fig:filter_resp_218} \& \ref{fig:232cspw_spectra_filter}, we show the matched filter responses for both the continuum spectral windows, as well as the integrated and shifted-stacked spectra of the 232.6~GHz contSPW in the latter figure.

\section{Rotational diagram analysis} \label{app:peak_dens}
This section of the appendix details the rotational diagram analysis for formaldehyde, to determine its excitation temperature $T_\mathrm{rot}$ and total column density $N_\mathrm{T}$ via a rotational diagram analysis \citep{Goldsmith_ea_1999}. We adopt a joint fitting procedure for both species by assuming a common $T_{\rm rot}$ and treating the $\rm CH_3OH/H_2CO$ column-density ratio as a free parameter.

Assuming optically thin emission, the column density of both molecules in the upper state of each transition, $N_\mathrm{u}$, can be expressed as $N_u^{\mathrm{thin}} = (4\pi S_\nu \Delta v)/(A_\mathrm{ul}\Omega hc)$, where $S_\nu \Delta \nu$ is the measured integrated line flux, $A_\mathrm{ul}$ is the Einstein $A$ coefficient, and $\Omega$ is the solid angle of the emitting area. Further assuming the lines to emit under local thermodynamic equilibrium (LTE), we can estimate the molecule's total column density $N_\mathrm{T}$ via

\begin{equation}
    N_u^{\mathrm{thin}} = \frac{N_T}{Q(T_{\rm rot})} g_u\exp(-E_u/kT_{\rm rot}),
\end{equation}

where $Q$ is the partition function of $\rm H_2CO$, and $E_u$ and $g_u$ the energy and degeneracy of the upper-state level of each molecular transition, respectively. Spectroscopic constants and partition functions for both molecules were consistently taken from the Cologne Database for Molecular Spectroscopy \citep[CDMS;][]{Endres_ea_2016}. Particularly, for $\rm H_2CO$ we assumed the statistical ortho-to-para ratio of 3, which is broadly consistent with the limited observational constraints available in the literature \citep{Terwisscha_ea_2021,Hernandez_ea_2024}.

\begin{figure}[t]
    \centering
    \includegraphics[width=0.75\linewidth]{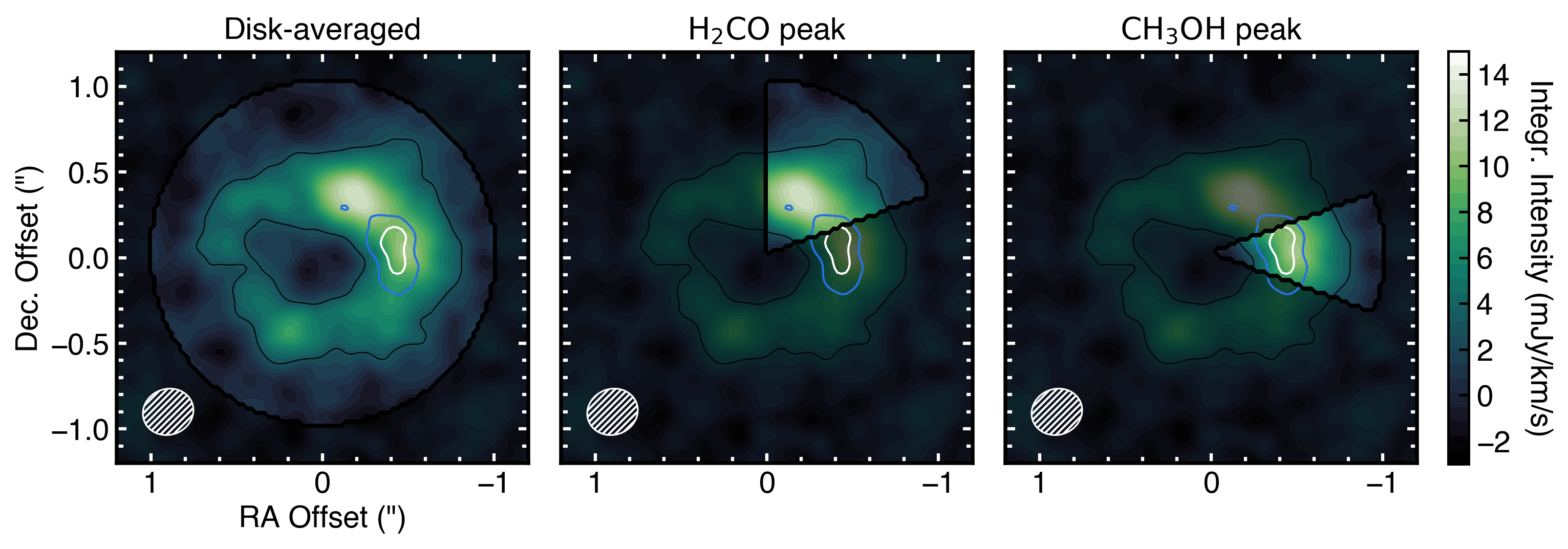}
    \caption{Flux masks used for the rotational-diagram analysis. All three panels show the integrated-intensity map of the $\rm H_2CO$ $J=3_{0,3}-2_{0,2}$ transition, with the $[5,7]\,\sigma$ blue and white contours of the methanol peak intensity overplotted, respectively. The bright regions indicate the masks used to extract the integrated fluxes for the different rotational-diagram analyses. From left to right, the integrated fluxes are measured over three emitting regions: an elliptical aperture with $R=1\farcs0$ for the disk-averaged flux, and two azimuthal wedges, also extending to $R=1\farcs0$, isolating the $\rm H_2CO$ ($PA=[-70,0]\,\rm deg$) and $\rm CH_3OH$ ($PA=[-110,-70]\,\rm deg$) emission peaks.}
    \label{fig:flux_masks}
\end{figure}

\begin{figure}[ht]
\centering

\begin{minipage}{0.32\textwidth}
    \centering
    \includegraphics[width=\linewidth]{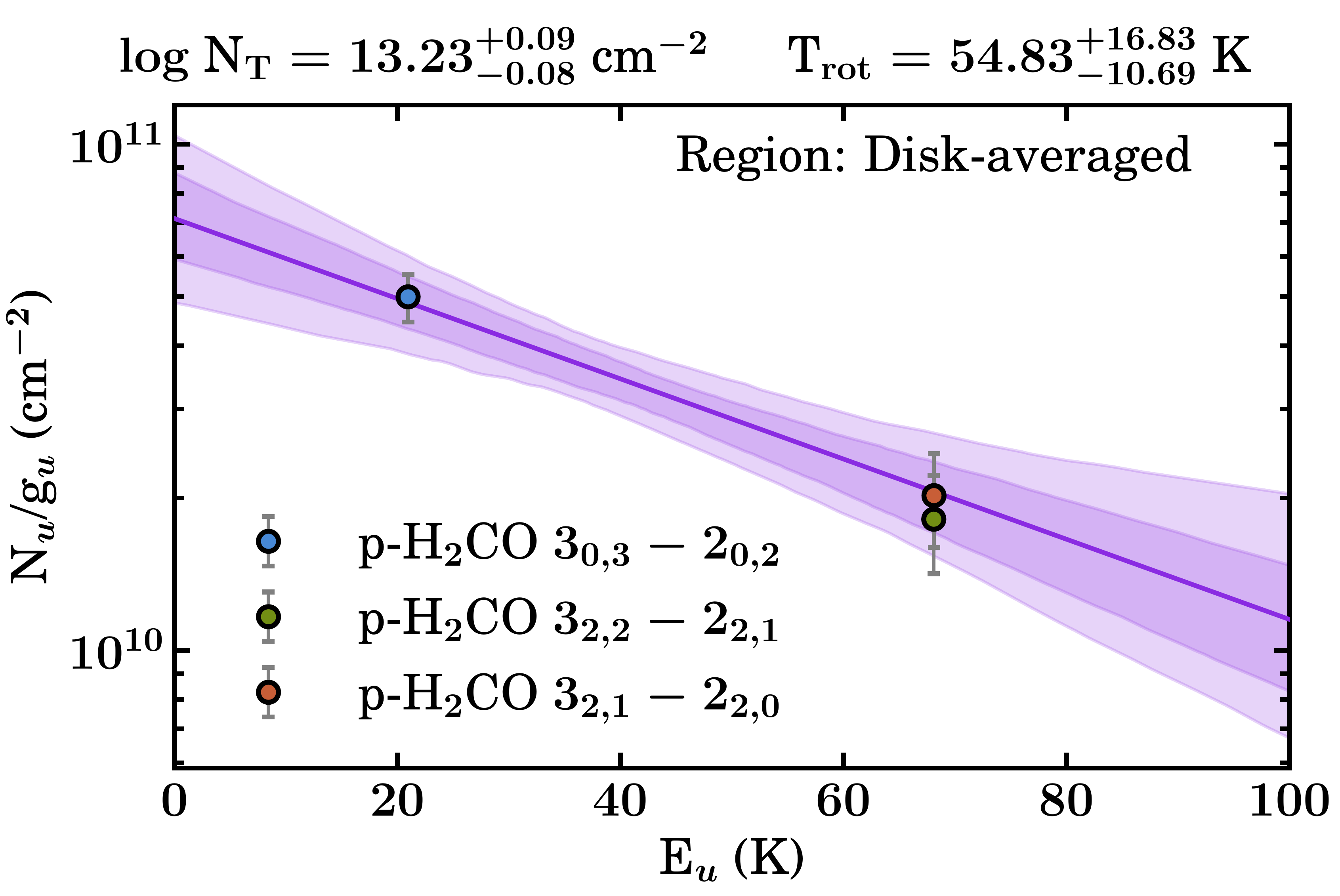}
\end{minipage}
\hfill
\begin{minipage}{0.32\textwidth}
    \centering
    \includegraphics[width=\linewidth]{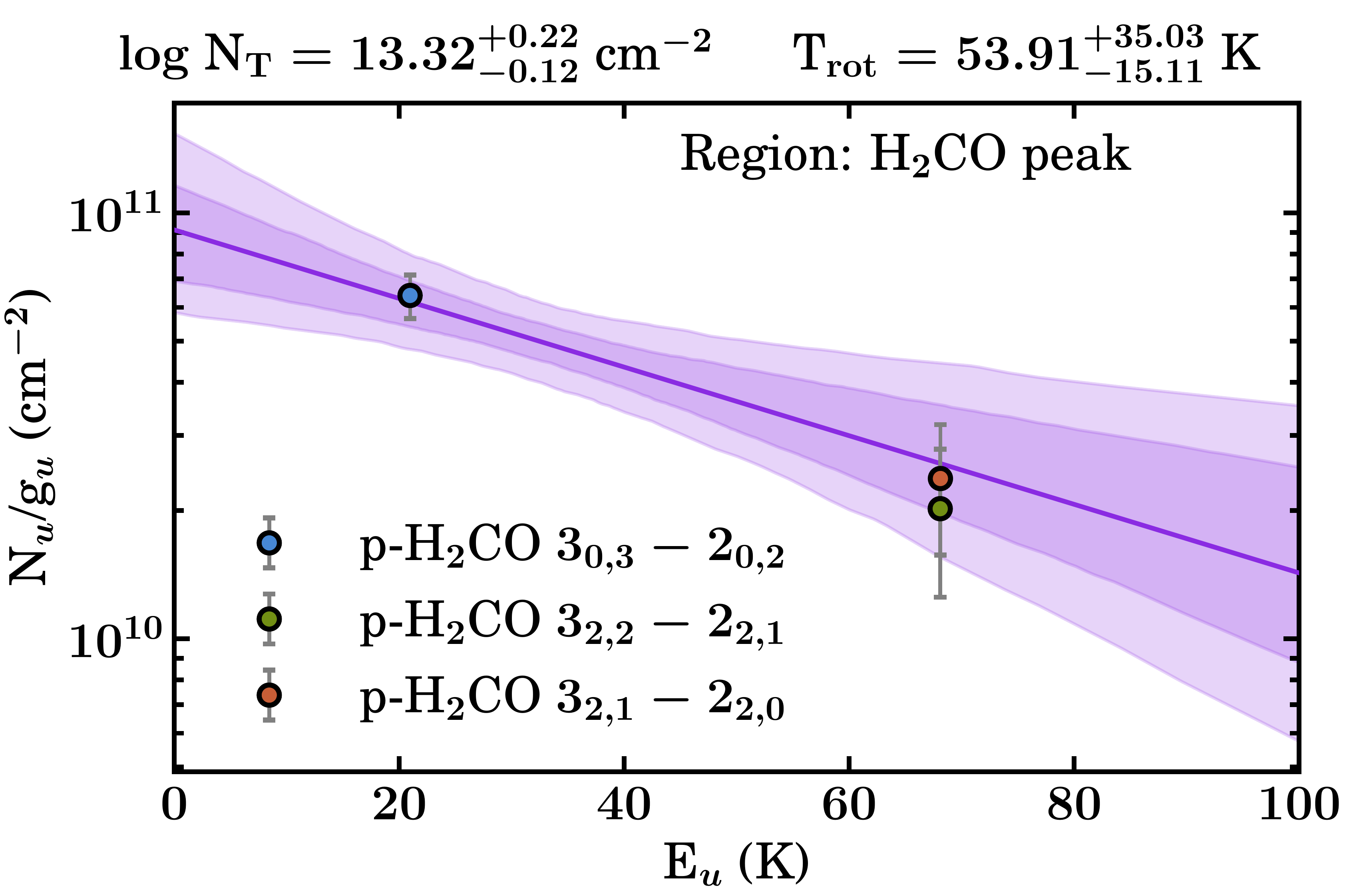}
\end{minipage}
\hfill
\begin{minipage}{0.32\textwidth}
    \centering
    \includegraphics[width=\linewidth]{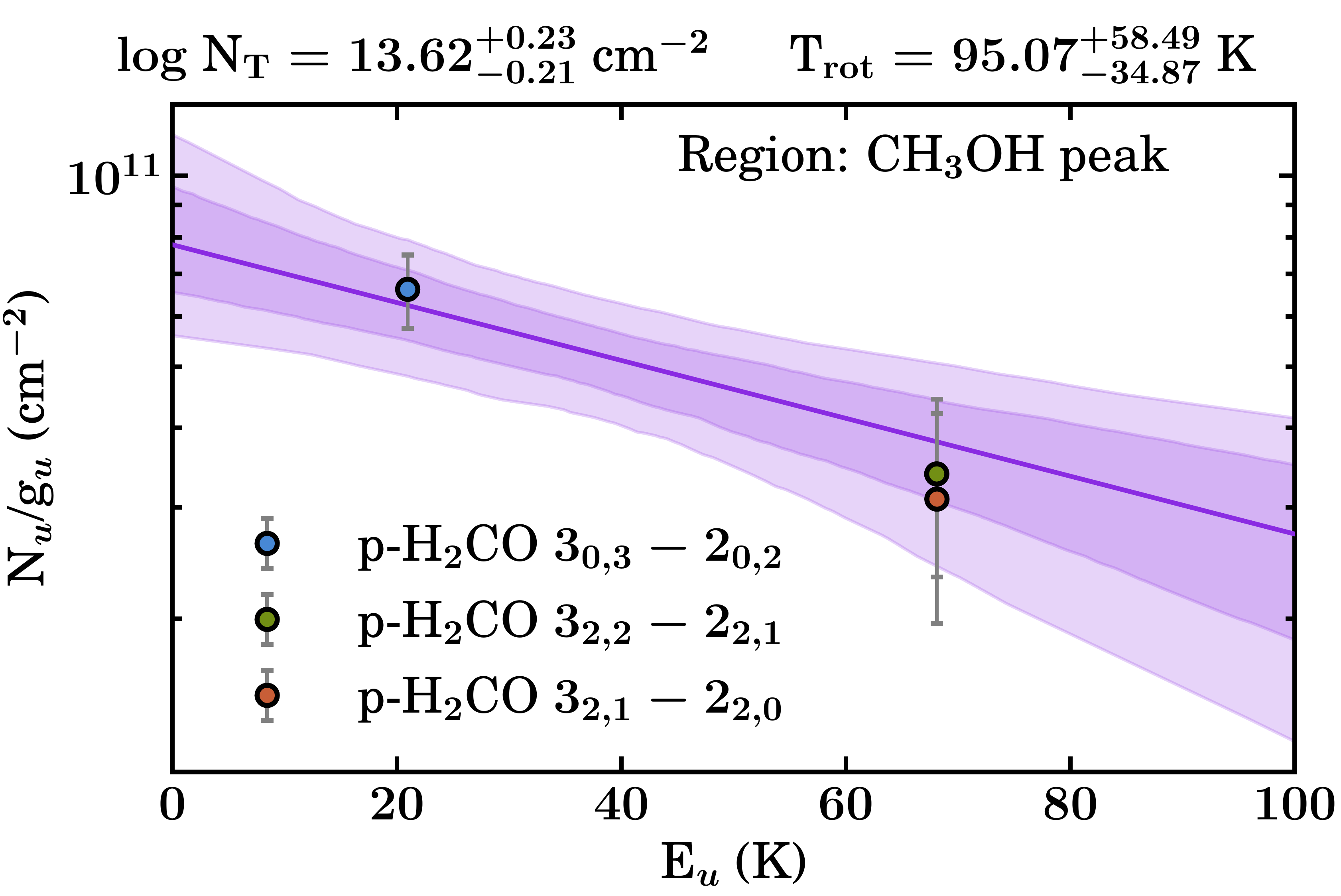}
\end{minipage}

\caption{Rotational diagrams of $\rm H_2CO$. For the disk-averaged region (left), $\rm H_2CO$ emission peak region (middle), and $\rm CH_3OH$ emission peak region (right). Data point colors match Fig.~\ref{fig:contspw_integr_lines}. Error bars include 10\% flux calibration uncertainty. The purple line shows the best fit, while shaded areas indicate $1\sigma$ (68\%) and $2\sigma$ (95\%) confidence intervals. Best-fit parameters are listed at the top.}
\label{fig:h2co_Trot}
\end{figure}

We measured disk integrated fluxes using the \texttt{average\_spectrum} function in \texttt{GoFish} \citep{Teague_2019_gofish}. Using the same geometrical properties as for the Keplerian masks \citep[see Tab. C.1 in][]{Stadler_ea_2026}, we measure the flux across three emitting regions: an elliptical aperture with $R=1\farcs0$ for disk-averaged fluxes, and azimuthal wedges isolating the $\rm{H_2CO}$ emission peak within a position angle of $PA=[-70,0]\,\rm deg$ and the $\rm{CH_3OH}$ peak for $PA=[-110,-70]\,\rm deg$, respectively. The applied flux masks is illustrated in Figure~\ref{fig:flux_masks} and the corresponding rotational diagrams are shown in Figure~\ref{fig:h2co_Trot}.

\section{Complimentary Figures} \label{app:figures}
\begin{figure}[t]
    \centering
    \includegraphics[width=0.5\linewidth]{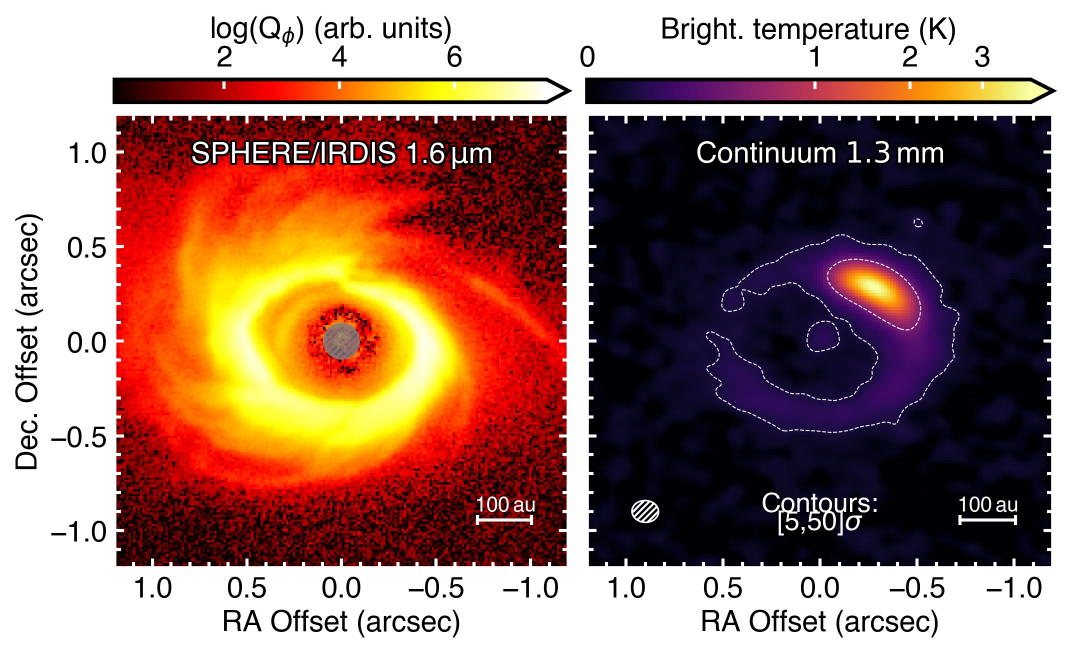}
    \caption{HD\,34700A dust observations for reference. SPHERE scattered light from \citet{Columba_ea_2024} and ALMA continuum from \citet{Stadler_ea_2026} using the Rayleigh-Jeans approximation to compute the dust brightness temperature.}
    \label{fig:scat_cont}
\end{figure}

\begin{figure}[t]
    \centering
    \includegraphics[width=\linewidth]{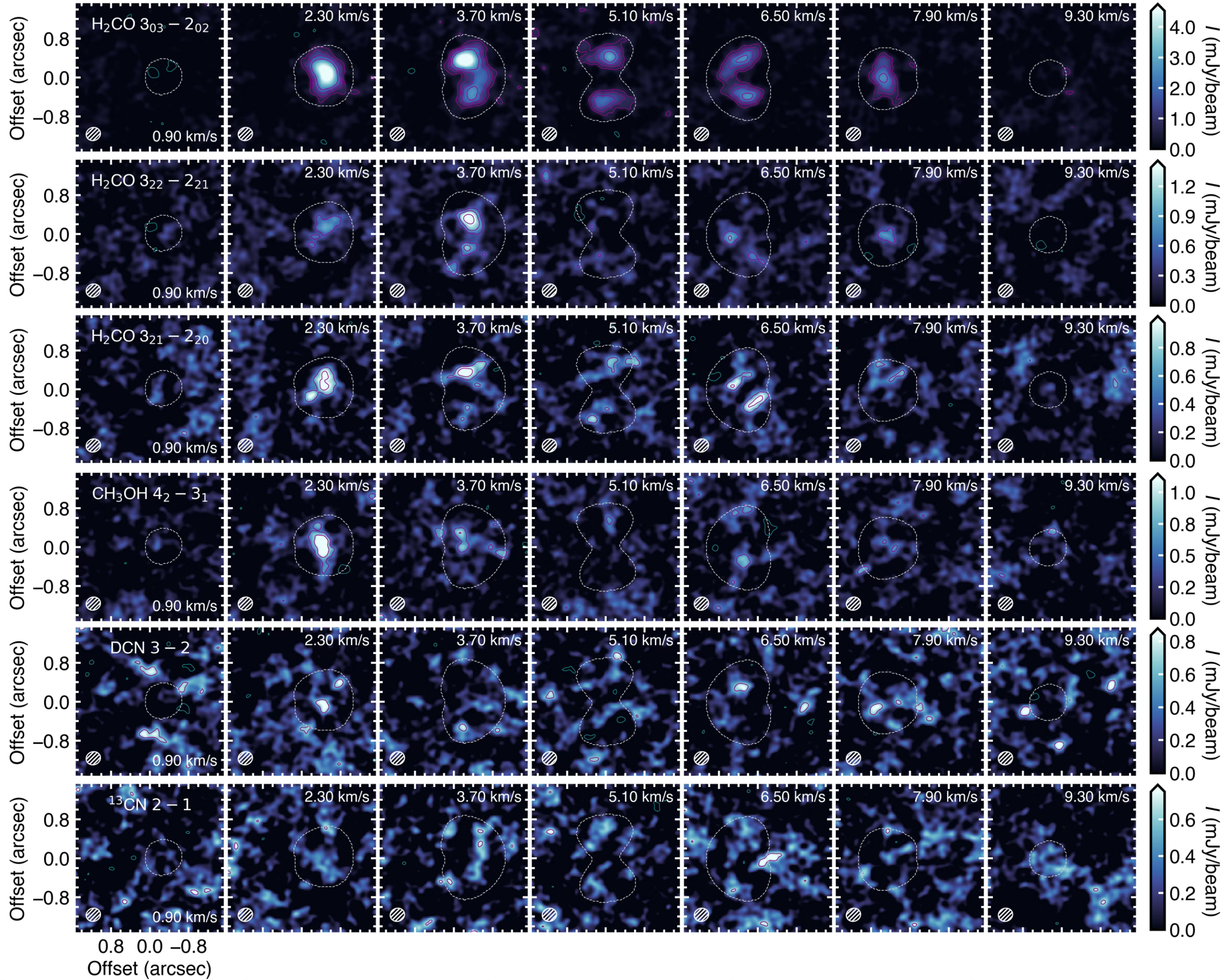}
    \caption{Molecular line channel maps. Each row shows a different molecular line, as annotated at the top of the leftmost channel. The line-of-sight velocities and beam sizes are shown in the top-right and lower-left corners of each channel, respectively. Contours are drawn at $[-3,3,5,8,12]\times \mathrm{RMS}$ for each molecular line (see values in column 7 of Table\,\ref{tab:line_detections}) in teal (negative values) and magenta (positive values) solid lines. The gray dashed contours in every channel indicate the extent of the Keplerian mask used for CLEANing.}
    \label{fig:channles}
\end{figure}

Figure~\ref{fig:scat_cont} shows dust observations of \sys{}. The channel maps of all detected molecular lines in this work are shown in Figure\,\ref{fig:channles}.


\FloatBarrier 
\clearpage

\end{appendix}
\end{document}